\documentclass[11pt]{article}
\usepackage[utf8]{inputenc}
\usepackage{lmodern}
\usepackage[T1]{fontenc}
\usepackage[margin=1in]{geometry}
\usepackage[hidelinks]{hyperref}
\hypersetup{pdftitle={Yet Another Parallel BFS: A Machine-Checked Lock-Free Work-Handoff Protocol},
            pdfauthor={Ivan Gnilomedov}}
\makeatletter
\def\@listI{\leftmargin\leftmargini \topsep 2pt \parsep 0pt \itemsep 1pt}
\let\@listi\@listI
\makeatother

\title{Yet Another Parallel BFS:\\ A Machine-Checked Lock-Free Work-Handoff Protocol}
\author{Ivan Gnilomedov}
\date{2026-08-20}

\begin{document}
\maketitle

\begin{center}
Artifact: \href{https://github.com/gnilomedov/yet-another-parallel-bfs}{\texttt{github.com/gnilomedov/yet-another-parallel-bfs}}, license MIT.
\end{center}

\begin{abstract}
We present a small lock-free work-handoff protocol for shared-memory parallel BFS, together
with machine-checked proofs of its safety and progress guarantees. ``Lock-free'' here means no
mutexes on the coordination path, not formal non-blocking progress. Persistent workers run a
level-by-level BFS and balance load through a single one-place task slot, instead of per-worker
steal-deques; the same slot carries the shutdown handshake that ends the search. We verify it
two ways: TLA+/TLC exhaustively for 2 and 3 workers, and Isabelle/HOL for any finite number
of workers, proving safety, deadlock-freedom, livelock-freedom and termination. The models are
sequentially consistent abstractions. The accompanying C++ illustrates the protocol rather
than being a verified refinement of it, and is stress-tested for races under ThreadSanitizer.
\end{abstract}

\section{Introduction}
Most fast parallel BFS~\cite{dobfs,gap} is already ``lock-free'' in the loose sense of using atomics, not locks;
that is expected, not new. This algorithm is not non-blocking as a whole: it waits for all nodes at
one BFS distance to finish before starting the next. That is what makes a node's first discovery
already carry its final distance, so one \texttt{visit} per node and correct distances hold at once. Nor do
we claim it is faster. We claim something smaller and easier to build on: a compact work-handoff
protocol, paired with a machine-checked proof that it cannot deadlock or loop forever.

We contribute: (i) the protocol - a level-by-level parallel BFS whose only shared work-transfer
is a single slot; and (ii) a machine-checked proof of its coordination that backs the design (bounded
TLA+/TLC~\cite{tlaplus}; Isabelle/HOL~\cite{isabelle} parametric in the worker count).

\section{The Algorithm}

\subsection{State}

\paragraph{Payload: the result.} \texttt{dist[v]} holds the BFS level of node \texttt{v}, unset until discovered. Several
workers may reach a node at once, so each cell is atomic: discovering \texttt{v} from a node at level $d$ is a
CAS of \texttt{dist[v]} from unset to $d{+}1$, won by exactly one worker, so exactly one visits \texttt{v}. This is the
standard level-by-level scheme with atomic claiming (PBFS~\cite{pbfs}); \texttt{dist} is the only shared per-node
state.

\paragraph{Shared coordination state.} All atomic:
\begin{itemize}
\item \textbf{task slot} - holds either: a node, an empty marker, or the done flag; the only channel for
      passing work between workers.
\item \textbf{empty-marker dispenser} - a counter running downward, issuing a fresh empty value on
      every claim, so no two empty markers are alike (the ABA guard of 2.3).
\item \textbf{active-worker counter} - how many workers have not declared themselves idle; zero means
      the search is over.
\item \textbf{level barrier} - \texttt{cur\_dist}, the level being processed, plus two counts: nodes left at this level
      (\texttt{cur\_dist\_count}) and nodes found for the next (\texttt{nxt\_dist\_count}).
\end{itemize}

\paragraph{Per-worker (thread-local) state.} None of it shared, so it needs no synchronization:
\begin{itemize}
\item \textbf{local FIFO queue} - the nodes this worker discovered and kept for itself.
\item \textbf{inactive indicator} - whether the worker is counted out of the active-worker counter.
\end{itemize}

\subsection{The worker loop}
Each worker repeats four steps until it exits.

\paragraph{Pick the next node.} If the worker's own queue is not empty, it takes the next node from there.
Otherwise it looks at the shared slot: if a node is there, it tries to claim it with a CAS, and if the
CAS loses, starts this step again; if the slot is empty, it sleeps until the slot changes. This path is
the delicate one: 2.3 has the protocol, Section 4 has the proof.

\paragraph{Wait for the node's level.} A node found at level $d{+}1$ may be picked up while other workers
are still finishing level $d$. The worker waits until \texttt{cur\_dist} reaches the node's level, which keeps the
search level-by-level, so the distances match a sequential BFS. This wait is the one place a stalled
worker stalls the others, and no level-by-level BFS avoids it.

\paragraph{Visit and relax.} The worker calls \texttt{visit(u)}, then for each neighbour \texttt{v} tries the \texttt{dist[v]} CAS
above. A won CAS means \texttt{v} is newly discovered and increments \texttt{nxt\_dist\_count}.

\paragraph{Schedule the discovered nodes.} A new node either stays in the finder's own queue or goes to
an inactive worker through the slot; 2.3 gives the conditions and the CAS. One mailbox instead of
per-worker steal-deques (cf.~\cite{chaselev}) is deliberate: the shared point stays minimal - one slot, one node
- because workers mostly feed themselves.

\paragraph{Closing the level.} Finishing a node decrements \texttt{cur\_dist\_count}. The worker that brings it to
zero moves \texttt{nxt\_dist\_count} in, bumps \texttt{cur\_dist}, and wakes everyone waiting for the next level.

\subsection{The coordination protocol}
The three pieces below are the contribution; they all act on the slot and the counter.

\paragraph{Handing out and claiming a node.} The slot carries one node from a worker with extra work to
a worker with none; both directions are a CAS on it, and either may lose without harm. \emph{Handing
out}, in the order the code checks them: the finder hands a node off only if its queue has more
pending entries (never its last node), at least one worker is inactive, and the slot is null; the CAS
comes last. If any check fails, or the CAS loses because someone else handed off first, the node is
enqueued in the local queue.

The CAS guards only the slot's previous value. The other two sit outside it: the local queue is
thread-local; the active count is read separately and may be stale by the time the CAS runs.
Versioning the empty marker is what makes that safe. If the parked worker claimed a node meanwhile,
the slot came back empty with a \emph{different} marker, so the CAS fails and the node is enqueued locally.
The models of Section 4 take the count read and the CAS as separate steps, so this interleaving is
among the ones they check; \textbf{Composed} matches the marker test exactly, and \textbf{DeadlockFreedom}
reads the slot fresh, proving more than the code needs.

\emph{Claiming}, likewise: read the slot into its snapshot; if it holds a node and this worker is idle,
rejoin the active count first; then CAS the slot from that node to a fresh empty value. A won CAS
yields the node; a lost one means another worker took it, so the claim starts again from the top.

Two details carry weight. Rejoining the active count \emph{before} the claim CAS means no worker
ever holds a node while counted as idle. And the fresh empty value - a versioned (tagged) CAS in
the sense of Michael and Scott~\cite{msqueue} - means the CAS fails if the slot was filled and emptied again
since the worker read it.

\paragraph{Counting active workers.} When a worker runs out of its own work and then sees the shared
slot null, it decrements the counter, sets its inactive indicator, and parks on the slot -- on the value
it already read, so a node published meanwhile ends the park at once. Both are reversed \emph{before} it
claims a node from the shared slot, never after. The pair always moves together, so the indicator
also stops a worker from decrementing twice, and the counter equals the number of workers not
marked idle. Section 4.2 proves that a zero counter means no pending work anywhere.

\textbf{Claim (no lost work).} If the slot holds a node, at least one worker is active.

\textbf{Proof.} Suppose not: a node sits in the slot while the counter is zero. Two cases.\\
\emph{No handoff ever ran:} trivial.\\
\emph{Some handoff ran:} take the last one. The worker that made it had a spare node at the time, so
it was active and the counter was positive, and it stays active at least until it next finds the slot
null. Since this was the last handoff, nothing refills the slot afterwards, so the counter was never
zero while that node sat there. Either way, contradiction.

\paragraph{Flagging all done.}
A worker that observes a zero counter enters the retrying done-CAS handshake of Section 3.

\subsection{The protocol in pseudo-code}
The handoff, claim, and shutdown steps of 2.3 in one place. Capitals mark the operations on shared
atomics; everything else is thread-local.

{\footnotesize
\begin{verbatim}
pick_next_node():  # return a node, or exit the worker
    if local queue nonempty:
        return local.pop()
    idle = false  # the inactive indicator
    loop:
        s = LOAD_ATOMIC(slot)
        if s == DONE:
            exit worker
        if s is not null:  # has a node, try to claim it
            if idle:  # reactivate before the CAS
                INCR_ATOMIC(active)
                idle = false
            if CAS(slot: s -> fresh_empty): return s
            continue  # lost CAS, retry
        if not idle:  # null slot -> go idle
            DECR_ATOMIC(active)
            idle = true
        if LOAD_ATOMIC(active) == 0:  # last worker awake -> finish
            until CAS(slot: s -> DONE) or LOAD_ATOMIC(slot) == DONE:
                s = LOAD_ATOMIC(slot)
            NOTIFY_ALL(slot)  # wake everyone parked
            exit worker
        WAIT_ATOMIC(slot != s)  # park until the slot changes

handoff_or_enqueue(v):  # while relaxing neighbour v
    if local queue nonempty:  # never give away the last node
        s = LOAD_ATOMIC(slot)
        if s is null and LOAD_ATOMIC(active) < num_workers:  # someone is parked
            if CAS(slot: s -> v): NOTIFY_ONE(slot); return  # handed off
    local.push(v)  # kept: no one to hand to, or the CAS lost
\end{verbatim}
}

\section{The Shutdown Step}
Termination is the delicate part of the protocol, because the done-CAS of 2.3 can lose: a worker's
snapshot may predate other workers' claims. The worker then reloads the slot and retries, \emph{without}
re-reading the counter, and exits only when its CAS wins or it sees the flag already set.

\textbf{Claim (zero is final).} Once the counter reaches zero, no worker claims a node again.

\textbf{Proof.} A worker decrements only with an empty queue and a null slot, so at zero every worker
sits in \texttt{pick\_next\_node} with nothing of its own. Re-incrementing needs a node in the slot; by the
no-lost-work claim of 2.3 there is none, and putting one there needs an active worker with a spare
node - there are none. (The counter does rise again as workers exit: bookkeeping, not work.)

\textbf{Claim.} Once the counter reaches zero, this loop finishes: some worker sets the done flag, and
then every worker exits.

\textbf{Proof.} A worker rejoins the active count \emph{before} its claim CAS and stays counted until that CAS
completes, so a zero counter means no claim is in flight; with the slot frozen apart from the single
step to the done flag, a losing CAS says only that the worker's snapshot is older than the freeze:
it reloads once, and its next CAS either wins or finds the flag already set. Whoever wins wakes
the rest; each sees the flag on its next load, or is woken while parked, and exits. TLC checks this
exhaustively at 2 and 3 workers (4.1); Isabelle proves it for any finite worker count, the one-reload
bound included.

\section{Verification}
We verify the protocol: an abstract shared-memory algorithm with sequentially consistent atomic
steps.

\subsection{TLA+/TLC (bounded)}
\begin{sloppypar}
A PlusCal model of the protocol (versioned slot, reactivate-then-claim, go-idle, the shutdown
step, the barrier, and handoff) is checked in full on a fixed 7-node graph. All invariants
(\texttt{TypeOK}; \texttt{VisitOnce}; \texttt{SlotTaskImpliesActive}, i.e.\ no lost work; \texttt{AtMostOneDone}; \texttt{AssertHolds};
\texttt{AtMostOneRetry}, i.e.\ at most one reload; \texttt{Correct}, i.e.\ levels equal a sequential BFS) and
\texttt{Termination} hold (TLC 2.19 from tla2tools 1.7.4, 20 cores):
\end{sloppypar}

\begin{center}
\begin{tabular}{rrrrl}
\hline
workers & distinct states & depth & time (1 run) & result \\
\hline
2 & 12{,}780 & 102 & 1 s & no error \\
3 & 6{,}178{,}675 & 127 & $\sim$3 min & no error \\
\hline
\end{tabular}
\end{center}

\subsection{What is proved}
By \emph{protocol correctness} we mean three coordination guarantees:
\begin{itemize}
\item progress without deadlock or livelock;
\item unique discovery, handoff and claim, plus barrier safety;
\item unique shutdown and level rollover, with nothing lost.
\end{itemize}
Each is a single statement, machine-checked in the proof assistant Isabelle2025; the invariants below
are its lemmas in the same development. All hold for any finite number of workers. The models do
not mention the graph; it appears only as a finite handoff budget. Numbering is the source's own;
hints appear only where the reason is not immediate.

\paragraph{Safety.}
\begin{itemize}
\item \textbf{INV 1} - a worker holding a node is counted active. \emph{Reactivation happens before the claim
      CAS, so the ``holds a node while uncounted'' window never exists.}
\item \textbf{INV 2} - a node in the slot implies an active worker (no lost work). \emph{Proved in 2.3.}
\item \textbf{INV 5} - the counter plus the idle indicators equals the worker count. \emph{Every change is a
      paired plus/minus one between the counter and one thread-local indicator.}
\item \textbf{INV 6} - an inactive worker cannot hand off. \emph{It can leave the idle loop only by reactivating
      first, and it never hands off inside that loop.}
\item \textbf{INV 9} - a parked worker is idle, and parks on an empty marker (downward counter), never
      on the done flag. \emph{To reach the park it passed the done check and the node branch.}
\item \textbf{INV 12} - each node enters the slot at most once, with all workers racing the same \texttt{dist[]}
      cell. \emph{The improve-only guard gives exactly one CAS winner, and only it may hand off.}
\item \textbf{At most one done} - the slot reaches the done flag at most once. \emph{That step needs slot = my
      snapshot, and no worker at the handshake ever holds the flag as its snapshot.}
\item \textbf{CONCLUSION} - a zero counter means no worker is active and the slot holds no work, so
      declaring done is safe. \emph{Both halves are contrapositives of INV 1 and INV 2.}
\end{itemize}

\paragraph{Progress.}
\begin{itemize}
\item \textbf{INV 3} - no busy re-claim: of the workers that see a node, exactly one claims it and the losers
      move on. \emph{Once the claim CAS wins, the node never returns to the slot (INV 12).}
\item \textbf{INV 4} - a handed-off node cannot remain in the slot at the end of any maximal modelled
      execution. \emph{A node in the slot would enable a claim, so no final state has one.}
\item \textbf{INV 7} - the counter reaches zero, the flag goes up, and every worker exits.
\item \textbf{Deadlock-freedom} - the search can never get stuck: in any state it can reach, either every
      worker has already exited, or at least one of them can still take a step.
\item \textbf{Termination} - from any reachable state the search reaches a final state. \emph{One lexicographic
      measure - a done-bit, the number of stale snapshots in flight, and a per-worker rank - strictly
      decreases on every step.}
\end{itemize}

\paragraph{Barrier.}
\begin{itemize}
\item \textbf{No discovered node is dropped.} Exactly one worker's decrement brings the level counter
      to zero; that worker reads and clears the next-level count. \emph{The counter always equals the
      nodes queued, in a worker's hands, or in the slot, so at zero nobody is left to increment and
      the count it reads is final.}
\item \textbf{INV 10} - the current level always drains to its last node, under \emph{every} schedule: no infinite
      run stays inside a level, and while work remains some worker can move.
\item \textbf{INV 11} - if the closing level found nodes, its rollover opens the next level with them; if none,
      the level count reaches zero and the next pick ends in the shutdown of 3.
\item \textbf{INV 13} - the level counters never go negative, and the level never runs backwards.
\end{itemize}

\subsection{Which model proves what}
Four theories, three models: \textbf{Livelock} reuses \textbf{DeadlockFreedom}'s. No Isabelle proof uses \texttt{sorry}
or \texttt{oops}.

\begin{itemize}
\item \textbf{DeadlockFreedom} - tracks the empty-marker dispenser, and what each worker last read
      from the slot and the counter. Proves INV 1, 2, 5, 6, 9, the CONCLUSION, the source
      \texttt{assert}, at most one done, the one-reload bound, and that the handshake never gets stuck.
\item \textbf{Livelock} - adds a measure that shrinks on every step. Proves termination and INV 3, 4, 7.
\item \textbf{Relax} - tracks the \texttt{dist[]} cells that workers race on. Proves INV 12, and that one worker
      wins each CAS.
\item \textbf{Composed} - tracks the slot with its empty marker, the local queues, the level counters and
      each worker's stale count read, with nodes marked only as current-level or next-level. Proves
      that the barrier and the handoff together never get stuck - no state can have every worker
      waiting at the barrier while the slot still holds a node - never loop for ever, and always reach
      a final state with nothing stranded: no node in the slot, every queue empty, both counters
      zero. Also INV 10, 11, 13, and that the worker closing a level reads a final next-level count.
\end{itemize}

Isabelle needs no fairness premise: every modelled step strictly decreases a well-founded measure,
so no infinite sequence of steps exists, and with deadlock-freedom every maximal sequence
ends final. An operating-system scheduler that starves an enabled worker is not modelled; the
TLA+ liveness check uses process fairness.

\subsection{Fidelity and scope}
The limits, plainly. (a) The C++ memory-ordering choices are outside the models; the stress and
ThreadSanitizer lanes are useful runtime checks, not verification. (b) The relax model assumes a
worker relaxes at the current level, which the code asserts at run time. (c) Isabelle does not prove
BFS distance correctness, or connect node visits to their graph-theoretic levels; those standard
BFS facts are outside the protocol proof. (d) \textbf{Composed} proves that the barrier and the handoff
together cannot deadlock, livelock, or fail to finish, stale count reads included; it abstracts the
active count itself, which \textbf{DeadlockFreedom} carries.

\section{Positioning and Related Work}
Every part is standard: level-by-level BFS with atomic claiming~\cite{pbfs}; work sharing versus steal-deques~\cite{chaselev};
the single-slot mailbox, i.e.\ a one-bounded channel; the versioned-CAS ABA guard~\cite{msqueue};
and packing fields into one CAS word. Termination detection here is a shared active-worker count,
the shared-memory analogue of the distributed schemes of Dijkstra-Scholten~\cite{ds} and Safra~\cite{safra} rather
than an implementation of either. Machine-checked concurrent objects are well established - verified
queues, locks and stacks under both SC and weak memory~\cite{cslsurvey,iris} - and the nearest neighbours on
the algorithm side are lock-free graph structures~\cite{nbgraph,kgraph}, which target linearizable \emph{data structures}
rather than one exact BFS run in parallel. We are not aware of prior work that names this mix -
one slot as the only load balancer, wired to counter-based termination in a level-by-level BFS. \textbf{Yet.}
What is rare is the combination: a small working protocol with a machine-checked proof.

\paragraph{A packed variant.} A second encoding packs the slot, the done flag, and the active count into
one 64-bit word, so each coordination update is a single atomic read-modify-write on that word
and no empty-marker dispenser is needed. It is easier to follow but less elegant, and the layout
caps the sizes: 30 bits of worker count, 32 of node index, one done flag. Both pass the same C++
gates; the models describe the encoding above, not the packed one.

\section{Availability}
Both C++ encodings, their harnesses, the TLA+ model and configs, and the Isabelle theories
are at \href{https://github.com/gnilomedov/yet-another-parallel-bfs}{\texttt{github.com/gnilomedov/yet-another-parallel-bfs}}, under the MIT license. The root
\texttt{Makefile} runs every check with \texttt{make all}; \texttt{make tla NW=3} selects the three-worker configuration.


{\footnotesize
\begin{thebibliography}{99}
\setlength{\itemsep}{0pt}\setlength{\parskip}{0pt}
\bibitem{pbfs} C.\ E.\ Leiserson and T.\ B.\ Schardl. A Work-Efficient Parallel Breadth-First Search Algorithm. SPAA 2010.
\bibitem{chaselev} D.\ Chase and Y.\ Lev. Dynamic Circular Work-Stealing Deque. SPAA 2005.
\bibitem{dobfs} S.\ Beamer, K.\ Asanovic, D.\ Patterson. Direction-Optimizing Breadth-First Search. SC 2012.
\bibitem{gap} S.\ Beamer, K.\ Asanovic, D.\ Patterson. The GAP Benchmark Suite. 2015.
\bibitem{msqueue} M.\ M.\ Michael and M.\ L.\ Scott. Simple, Fast, and Practical Non-Blocking and Blocking Concurrent Queue Algorithms. PODC 1996.
\bibitem{ds} E.\ W.\ Dijkstra and C.\ S.\ Scholten. Termination Detection for Diffusing Computations. Information Processing Letters, 1980.
\bibitem{safra} E.\ W.\ Dijkstra. Shmuel Safra's version of termination detection. EWD998.
\bibitem{tlaplus} L.\ Lamport. Specifying Systems: The TLA+ Language and Tools. 2002.
\bibitem{isabelle} T.\ Nipkow, L.\ C.\ Paulson, M.\ Wenzel. Isabelle/HOL: A Proof Assistant for Higher-Order Logic. 2002.
\bibitem{cslsurvey} I.\ Sergey, A.\ Nanevski, A.\ Banerjee. Mechanized Verification of Fine-Grained Concurrent Programs. PLDI 2015.
\bibitem{iris} R.\ Jung, R.\ Krebbers, J.-H.\ Jourdan, A.\ Bizjak, L.\ Birkedal, D.\ Dreyer. Iris from the Ground Up. JFP 28, 2018.
\bibitem{nbgraph} B.\ Chatterjee, S.\ Peri, M.\ Sa, N.\ Singhal. A Simple and Practical Concurrent Non-Blocking Unbounded Graph with Linearizable Reachability Queries. ICDCN 2019.
\bibitem{kgraph} A.\ Kallimanis and E.\ Kanellou. Wait-Free Concurrent Graph Objects with Dynamic Traversals. OPODIS 2015.
\end{thebibliography}
}
\end{document}